\documentclass{article}

\usepackage{arxiv}

\usepackage[utf8]{inputenc} 
\usepackage[T1]{fontenc}    
\usepackage{hyperref}       
\usepackage{url}            
\usepackage{booktabs}       
\usepackage{amsfonts}       
\usepackage{nicefrac}       
\usepackage{microtype}      
\usepackage{graphicx}
\usepackage{natbib}
\usepackage{doi}
\usepackage{float}
\usepackage[acronym,nomain,nonumberlist]{glossaries}
\usepackage{orcidlink}
\usepackage{multirow}

\usepackage[most]{tcolorbox}
\usepackage{listings}
\usepackage{xcolor}

\lstdefinestyle{code}{
    basicstyle=\ttfamily\small,
    keywordstyle=\color{blue!70!black},
    commentstyle=\color{gray},
    stringstyle=\color{green!40!black},
    breaklines=true,
    columns=fullflexible,
    keepspaces=true,
    showstringspaces=false,
    aboveskip=6pt,
    belowskip=6pt
}

\newtcolorbox{benchmarkexample}{
    enhanced,
    breakable,
    colback=white,
    colframe=black!60,
    boxrule=0.5pt,
    arc=0pt,
    left=8pt,
    right=8pt,
    top=8pt,
    bottom=8pt
}

\hypersetup{hidelinks}

\newacronym{llm}{LLM}{Large Language Model}
\newacronym{wds}{WDS}{Water Distribution Systems}
\newacronym{rag}{RAG}{Retrieval-Augmented Generation}
\newacronym{mcp}{MCP}{Model Context Protocol}
\newacronym{slm}{SLM}{Small Language Model}
\newacronym{sft}{SFT}{Supervised Fine-Tuning}
\newacronym{lora}{LoRA}{Low-Rank Adaptation}
\newacronym{spr}{SPR}{Synthetic Pass Rate}
\newacronym{csy}{CSY}{Correct-Solution Yield}
\newacronym{pp}{pp}{percentage points}

\title{Specializing Language Models for EPANET Coding through Synthetic Data Generation and Fine-Tuning}

\author{
    \bfseries
    Oriol Alàs$^{1}$\,\orcidlink{0009-0001-6875-922X} \quad
    Ian Palacín$^{1}$\,\orcidlink{0009-0000-0148-7437} \quad
    Lluís Echeverria$^{1}$\,\orcidlink{0000-0003-4037-5192}
    \\[5pt]
    \bfseries
    María del Carmen Ramírez-Trujillo$^{1}$\,\orcidlink{0009-0007-3290-0029} \quad
    Marcel Ortiz$^{1}$\,\orcidlink{0000-0002-4876-5753} \quad
    Júlia Machetti-Vallverdú$^{1}$\,\orcidlink{0000-0002-2711-8901}
    \\[10pt]
    \normalfont
    $^{1}$Eurecat, Technology Centre of Catalonia,
    Department of Applied Artificial Intelligence, Lleida, Spain
    \\[4pt]
    \small
    \texttt{\{oriol.alas, ian.palacin, lluis.echeverria,}\\
    \texttt{mcarmen.ramirez, marcel.ortiz, julia.machetti\}@eurecat.org}
}

\date{}

\renewcommand{\headeright}{}
\renewcommand{\undertitle}{}

\hypersetup{
pdftitle={A template for the arxiv style},
pdfsubject={q-bio.NC, q-bio.QM},
pdfauthor={David S.~Hippocampus, Elias D.~Striatum},
pdfkeywords={First keyword, Second keyword, More},
}

\begin{document}
\maketitle

\begin{abstract}
Generative and agentic artificial intelligence is transforming system operation and management across diverse engineering domains, enabling natural-language interaction, automated workflows, and intelligent decision support. Frontier Large Language Models (LLMs) demonstrate increasing capabilities in domain-specific engineering tasks, including the operation of Water Distribution Networks (WDNs). However, reliance on proprietary models introduces recurring costs, vendor lock-in, and security and data confidentiality concerns. Alternatively, custom fine-tuning and deployment of LLMs can be prohibitive due to training data scarcity and substantial computational and maintenance costs.

This work proposes a two-stage framework for developing resource-efficient EPANET coding agents based on open-weight language models, combining synthetic data generation with targeted fine-tuning. First, a synthetic data-generation pipeline constructs natural-language problem descriptions and corresponding code solutions through automated generation and iterative quality validation. Second, six open-weight Qwen2.5-Coder models are fine-tuned on the generated corpus, resulting in EPANET-Coder, a family of domain-specialized models for EPANET modelling tasks.

We evaluate the framework against prompting-based approaches, general-purpose LLMs, and state-of-the-art code generation models across different coding scenarios. EPANET-Coder-32B outperformed all evaluated frontier models, surpassing the best-performing one (GPT-6 Astra) by 3.1 percentage points at lower inference costs, while fine-tuning consistently improved performance, with gains of up to 73.96 percentage points over the respective base models. These findings demonstrate that the framework provides a practical and scalable approach for developing resource-efficient, domain-specialized AI coding assistants that enable local deployment without transmitting sensitive data to external providers, reducing vendor dependence and protecting data confidentiality.

\end{abstract}


\section{Introduction}

The rapid evolution of Generative Artificial Intelligence and, more recently, agentic AI systems, is reshaping software development and engineering practice. \glspl{llm} have demonstrated remarkable capabilities in natural-language understanding, code generation, reasoning, and autonomous task execution, enabling engineers to interact with complex software ecosystems using conversational interfaces rather than traditional programming workflows \citep{dong2026survey, openai2024gpt4}. These advances have led to the emergence of AI coding assistants capable of generating, explaining, debugging, and modifying code across a wide range of programming languages and application domains \citep{jiang2026survey, vaithilingam2022expectation}. Empirical studies have further shown that AI coding assistants can substantially improve engineering productivity by accelerating software development tasks and reducing implementation effort, with productivity gains demonstrated in both controlled experiments and large-scale industrial deployments \citep{chatterjee2024copilot, cui2026effects, peng2023productivity}.

The water sector is well positioned to benefit from these developments. The planning and operation of water infrastructure increasingly depend on sophisticated computational models, heterogeneous data sources, and interconnected software tools \citep{daniel2023digital}. Within this context, \glspl{wds} rely extensively on hydraulic and water-quality models to support network design, operational planning, pump scheduling, leakage management, resilience assessment, contamination analysis, and digital-twin applications. EPANET has become the de facto standard for simulating pressurized \glspl{wds} and constitutes the computational foundation of numerous research and operational tools \citep{rossman2000epanet}. However, despite its widespread adoption, developing and maintaining custom EPANET-based applications generally requires direct interaction with the EPANET Programmer's Toolkit or associated libraries, such as EPyT \citep{kyriakou2023epyt}, together with sufficient programming expertise to integrate, automate, and extend modelling workflows \citep{iglesiasrey2017epanet}. Engineers must translate operational objectives into executable procedures, configure appropriate application programming interfaces, manipulate network components, execute hydraulic or water-quality simulations, and process the resulting outputs. Consequently, developing and automating EPANET-workflows remains a time-consuming and technically demanding process, creating barriers to the implementation and adaptation of hydraulic and water-quality modelling applications.

AI-powered coding assistants capable of interpreting natural-language requests and generating functional EPANET code could therefore lower the technical barrier to developing, maintaining and interacting with hydraulic-modelling applications. Domain-oriented coding systems have been investigated in areas such as bioinformatics, where \glspl{llm} are required to combine programming competence with specialized scientific libraries and biological knowledge \citep{tang2024biocoder}, and in domain-specific programming and modelling languages, where targeted adaptation can substantially improve syntactic and executable correctness \citep{delgado2026framework}. Such applications are closer to EPANET programming than conventional code-generation benchmarks because they require models to correctly use uncommon software interfaces, represent domain constraints, and translate natural-language specifications into technical executable workflows.

Early applications of LLMs in the water sector have primarily focused on domain knowledge, information access, and workflow orchestration rather than executable engineering code generation. WaterGPT showed that an open model can be adapted to water-related question answering through domain-specific continued pre-training and supervised fine-tuning, supported by a dedicated benchmark spanning multiple water-resource topics \citep{ren2024watergpt}, while HydroLLM explored parameter-efficient fine-tuning across open models of different sizes and demonstrated both the benefits of domain specialization and the fact that larger models do not necessarily perform better when training data are limited in scale and complexity \citep{kizilkaya2025hydro}. In parallel, other research has treated \glspl{llm} as natural-language interfaces for coordinating established numerical models, data services, and analytical tools. IWMS-LLM uses \glspl{llm} to interpret user requirements and coordinate water-resource workflows while relying on deterministic computational models \citep{he2025iwms}. More recent multi-agent approaches, such as Water-MAS, distribute planning, execution, and verification among specialized agents. They also use instruction-data decoupling to reduce the computational burden of processing extensive environmental datasets. This task decomposition enables smaller models to approach larger-model performance in water sampling and water-quality forecasting \citep{lin2026watermas}. Broader decision-support frameworks, such as WaterAdmin \citep{wen2026wateradmin}, use \glspl{llm} to coordinate predefined tools or interpret outputs instead of learning domain-specific programming skills. This dependence increases computational cost, latency, and system complexity, while making it difficult to separate the contribution of the underlying language model from that of retrieval, prompting, tool execution, and self-correction. Collectively, these studies demonstrate the growing feasibility of natural-language-driven water management and highlight the value of domain adaptation, modular orchestration, and multi-agent architectures. However, general-purpose \glspl{llm} remain unreliable for specialized engineering software because their training data contain limited coverage of niche engineering libraries, leading to errors such as hallucinated APIs, incorrect parameter usage, obsolete methods, and programs that execute successfully but fail to perform the intended engineering task \citep{ji2023hallucination}.

Initial studies have begun to investigate natural-language interaction with \gls{wds} simulation software. In particular, \gls{rag} \citep{lewis2020retrieval} has been investigated as a means of improving how large language models interact with domain-specific \gls{wds} simulation tools. LLM-EPANET is an agentic framework that converts natural-language requests into executable EPANET workflows  \citep{goldshtein2026water}, combining \gls{rag}, domain-specific prompting, code execution, error detection, and iterative self-debugging to generate and refine EPANET code. EPANET-Agentic \citep{wang2026epanetagentic} introduced a modular multi-agent architecture that decomposes user requests into specialized subtasks for network operations, code generation, and result interpretation. A complementary approach was proposed by \citep{zanutto2026conversational} who introduced a \gls{mcp} server enabling conversational hydraulic modelling through predefined simulation tools, rather than directly generating executable EPANET code. Collectively, these frameworks represent significant advances in natural-language-driven \gls{wds} simulation by demonstrating the effectiveness of \gls{rag}, agent-based task decomposition, executable tools, and human oversight. Although retrieval provides access to up-to-date documentation and project-specific information, such systems rely heavily on general-purpose models supported by retrieval, tool use, and agentic orchestration. Hence, further work is needed to improve the procedural knowledge required for reliable programming and to investigate whether such expertise can be embedded in \gls{slm}. Fine-tuning and retrieval should therefore be viewed as complementary rather than competing approaches: fine-tuning can internalize recurring procedural knowledge, whereas retrieval provides access to evolving documentation and application-specific information. The present work focuses on the former by investigating how much EPANET-specific programming expertise can be embedded directly within an open \gls{slm}.

In parallel, reliance on proprietary frontier models introduces additional economic, technical, and strategic constraints. Cloud-based \gls{llm} services expose organizations to changing prices, usage limits, model deprecations, service availability, data-governance requirements, and evolving usage policies that are entirely outside their control \citep{demirer2025intelligence}. As applications become tightly integrated with a particular API and its proprietary features, migration to alternative models may require substantial redevelopment, reinforcing vendor lock-in and reducing organizational control over critical software infrastructure \citep{oparamartins2016vendor}. Moreover, externally hosted models may be unsuitable for utilities or engineering organizations that process sensitive network models, security-relevant infrastructure data, or confidential client information.

Self-hosting large open-weight models reduces dependence on external providers but requires high-performance inference infrastructure, specialized deployment expertise, continuous monitoring, security controls, and model-lifecycle management, resulting in high deployment and maintenance costs \citep{samsi2023watts}. Hence, deploying a very large general-purpose model to perform a constrained set of EPANET programming operations may be technically inefficient and economically unjustified.

In this scenario, \glspl{slm} provide a potentially more practical alternative for well-defined engineering tasks. Their smaller parameter counts reduce memory requirements and inference costs and facilitate local or on-premises deployment \citep{wang2025survey}. However, unadapted \glspl{slm} generally possess weaker reasoning and code-generation capabilities than frontier \glspl{llm}. Their viability therefore depends on whether targeted fine-tuning can encode the procedural knowledge required for a specific domain. Recent work on natural-language-to-domain-specific code generation has shown that fine-tuned \glspl{slm} can outperform larger RAG-based solutions while substantially reducing inference latency and deployment cost \citep{nair2026slm}. Likewise, studies on rare domain-specific modelling languages have demonstrated that targeted fine-tuning can improve execution accuracy, although semantic correctness and constraint reasoning remain more challenging than syntactic code generation \citep{kadioglu2026learn2zinc}.

However, obtaining competitive performance from \glspl{slm} requires high-quality domain-specific training data, which are often unavailable in specialized scientific and engineering applications. Unlike general-purpose programming, EPANET modelling libraries, such as EPyT, offer few publicly available examples that pair natural-language engineering tasks with complete, executable, and validated code. \citep{goldshtein2026water} introduced a curated benchmark of natural-language \gls{wds} modelling queries accompanied by validated reference implementations and expected outputs. Nevertheless, the available corpus remains limited in scale and was primarily designed for evaluation rather than for training domain-specialized language models. Consequently, constructing a sufficiently large and diverse corpus for fine-tuning requires generating additional tasks that cover a broader range of EPANET operations, simulation settings, and programming patterns.

Synthetic data generation has emerged as a practical alternative for building code instruction datasets \citep{luo2024wizardcoder}, although current methodologies typically assume access to abundant seed data, focus on general software engineering tasks, or rely on proprietary \gls{llm}-based distillation processes. OSS-Instruct \citep{wei2024magicoder}generates programming tasks and solutions from open-source code snippets used as seeds, while OpenCodeInstruct \citep{ahmad2025opencodeinstruct} extends this approach by adding generated tests, execution feedback, code-coverage analysis, and \gls{llm}-based quality assessment. KODCODE \citep{xu2025kodcode}  similarly generates question–solution–test triplets and retains examples through execution-based self-verification, whereas Sol-Ver \citep{lin2026solve} and ZeroCoder \citep{fan2026zerocoder} jointly improve code and test generation by exploiting solver–verifier interaction and execution feedback. These approaches demonstrate that synthetic code datasets can be constructed at scale without relying entirely on manually annotated examples. Other methods focus on automatically deriving executable benchmarks from existing repositories. DomainEval \citep{zhu2025domaineval} extracts tested functions and uses \glspl{llm} to generate natural-language task descriptions, while CodeBenchGen \citep{xie2024codebenchgen} transforms repository fragments into self-contained executable problems with generated tests. However, these methods depend on the availability of representative source code and existing test coverage, which are limited for specialized engineering libraries. Despite their strengths, current synthetic data pipelines are not directly sufficient for EPANET. Constructing reliable tests is substantially more challenging because the expected outputs are strongly dependent on the characteristics and configuration of \glspl{wds}. The challenge is therefore not only to generate many instruction-code pairs, but to ensure that they are aligned, executable and validated in \glspl{wds}.

In summary, the existing literature reveals a clear progression from water-domain question answering to \gls{llm}-driven workflow orchestration and, more recently, to agentic interaction with \glspl{wds} simulators. Nevertheless, several gaps remain. First, existing water-domain models are primarily trained for factual question answering rather than executable code generation. Second, current EPANET assistants rely predominantly on general-purpose, often proprietary \glspl{llm} supplemented through prompting, \gls{rag}, multi-agent orchestration, and iterative code repair. Finally, comparatively, little attention has been given to the relationship between EPANET code-generation accuracy and computational efficiency.

Our work addresses these limitations through a two-stage framework for developing a resource-efficient EPANET coding assistant based on open \glspl{slm}. The first stage introduces a systematic synthetic-data-generation and validation pipeline for constructing natural-language problem-code pairs that cover representative EPANET programming operations. Rather than directly distilling the behaviour of a proprietary model, the proposed process uses iterative generation and executable verification to produce high-quality domain-specific training data. In the second stage, the resulting corpus is used to fine-tune an open-weight \gls{slm}, enabling it to specialize in EPANET code generation while maintaining the efficiency advantages of \glspl{slm}. For demonstration and capabilities comparison, we fine-tune and benchmark six open-weight Qwen2.5-Coder models. The specialized models are evaluated, in terms of performance and cost, against state-of-the-art general-purpose language models. Therefore, the contributions of this work are threefold:

\begin{enumerate}
    \item We propose a pipeline for constructing synthetic datasets of natural-language problem descriptions and executable EPANET code solutions.
    \item We demonstrate that \glspl{slm} can be specialized for EPANET programming through targeted fine-tuning.
    \item We provide a benchmark of \glspl{slm} across multiple model sizes, comparing their performance with that of frontier \glspl{llm} in terms of coding accuracy, computational requirements, and inference costs.
\end{enumerate}

Accordingly, the principal contribution of this work lies not in demonstrating that an \gls{llm} can interact with EPANET, an ability already established by recent agentic frameworks, but in determining whether EPANET programming competence can be efficiently embedded within the parameters of a comparatively small, easily deployable model. By combining validated synthetic training data with targeted fine-tuning, the proposed framework seeks to reduce dependence on proprietary frontier models and complex inference-time orchestration while preserving the accuracy required for specialized engineering workflows and information confidentiality. More broadly, the framework provides a transferable methodology for developing resource-efficient coding assistants in scientific and engineering domains where high-quality executable training data are scarce.

\section{Materials and Methods}

\begin{figure}[H]
    \centering
    \includegraphics[width=0.9\linewidth]{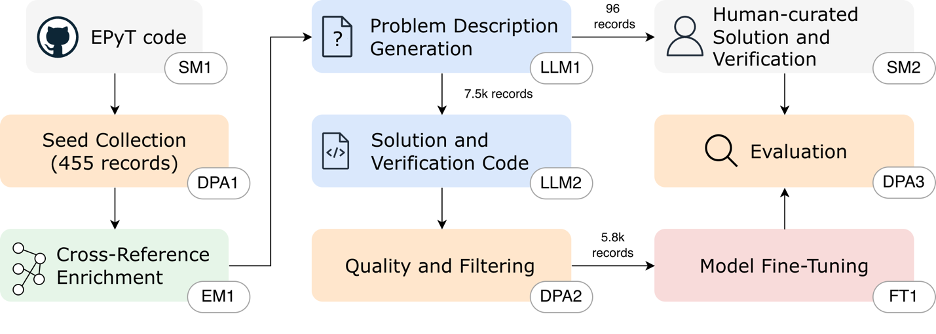}
    \caption{Proposed methodology schema. From seed code extraction and refinement to dataset generation, model fine-tuning and validation. Colours indicate Source Materials (SM, gray), automatic Data Preparation and Assessment (DPA, orange), enrichment using an Embedding Model (EM, green), usage of generative Large Language Model inference (LLM, blue) and model Fine-Tuning (FT, red). Numerical suffixes identify individual components within each category.}
    \label{fig:overview}
\end{figure}

The proposed two-stage framework comprises a synthetic data generation and validation pipeline, followed by the fine-tuning of open-weight \glspl{slm}. The first stage covers EPyT API extraction, problem generation, solution and verification-code generation and filtering, as illustrated in Figure \ref{fig:overview}. Although the generative AI components within this process relied on general-purpose language models, the pipeline incorporated domain-specific contextual information, iterative refinement, automated validation, and multiple generation attempts. These mechanisms aimed to reduce unsupported assumptions, API misuse, and other errors that could compromise the quality of the generated data. In the second stage, the resulting validated dataset was used to fine-tune smaller, locally deployable language models. The specialized models were subsequently assessed through a comparative benchmark. This approach shifts reliance on general-purpose language models towards offline dataset generation, reducing the need for computationally expensive models and complex orchestration during deployment-time inference.

The synthetic data generation and validation pipeline involved six language-model components with distinct responsibilities: a problem generator $LM_{problem}$, responsible for generating natural-language programming problems; a schema generator ${LM}_{schema}$, responsible for defining the expected output JSON Schema for each problem; a solution coder $LM_{coder}$, responsible for generating candidate solutions; a tester $LM_{tester}$, responsible for generating network-specific verification code; an execution reviewer $LM_{exec}$, responsible for analysing execution failures and guiding revisions; and a final reviewer $LM_{final}$, responsible for assessing the consistency and completeness of the generated solution and verification code. 

\subsection{Extraction of seed code}

The synthetic data-generation pipeline begins by extracting a structured collection of available EPyT methods and their associated documentation (Figure \ref{fig:overview}, SM1). In this study, seed code refers to the existing EPyT library methods and their associated source code and documentation, which serve as the initial reference material for generating domain-specific programming problems and their corresponding code solutions. A static abstract-syntax-tree analysis extracted every public method of the main class (Figure \ref{fig:overview}, DPA1). For each method we collected, its name, signature, full docstring, description, usage examples, cross-references to related methods, and the complete source code. After removing methods belonging to a separate multi-species extension sub-API, the final seed collection contained 455 records.

Docstring cross-references were used to enrich the context provided to the generator. However, they were sometimes missing or contained typographic errors. Edit-distance matching was used to canonicalize reference names that did not exactly match a known method. To fill methods without cross-references, a nearest-neighbour index was built using all-MiniLM-L6-v2 embeddings \citep{reimers2019sentencebert} of each method’s description. Then, the five most semantically similar methods were retrieved to fill the missing cross-references. Together, the corrected docstring references and retrieved neighbours provided each method with a list of functionally related methods (Figure \ref{fig:overview}, EM1).

\subsection{Generating Problem Description}

The problem-generation stage used the extracted and enriched EPyT methods to construct synthetic natural-language programming problems grounded in API documentation and source code. Following the OSS-Instruct prompting strategy introduced in MagicCoder \citep{wei2024magicoder}, each seed contained the source code and documentation of a randomly selected EPyT method. In half of the instances, additional methods were sampled uniformly; in the other half, they were selected from methods related to the seed method.

Drawing further inspiration from MagicCoder, the $LM_{problem}$ produced both a problem description and a plausible reference EPyT code solution in the same call (Figure \ref{fig:overview}, LLM1). Although the reference solution was subsequently discarded, generating it encouraged the model to formulate a problem that was concrete, well-scoped, and solvable. Additionally, minimum and maximum length constraints were randomly assigned to each generation request to introduce variability in the complexity and level of detail of the problem descriptions, following \citep{liu2024apigen}.

A subset of 96 problems from these two preliminary runs was selected and manually annotated with solution, output schema and verification code to form the final benchmark (Figure \ref{fig:overview}, SM2). These problems were also used to develop and assess the strategies for automatically generating and validating code solutions. An example of one annotated record can be found in Supplementary Materials.

\subsection{Improving Problem Description}

The generated problem descriptions were subsequently refined by different prompts to improve their quality (Figure \ref{fig:overview}, step LLM1). $LM_{problem}$ checked that the function signature was stated, clarified EPyT index semantics and entity types, distinguished network configuration properties from computed simulation results, specified when results should be measured, and established how far the hydraulic or quality simulation must run if required. Each step received the description revised by the preceding stage. These steps addressed some of the causes of unsuccessful queries identified by \citep{goldshtein2026water}. Processing these aspects separately was intended to reduce the risk of introducing unsupported details.

After the problem description had been improved through the clarification pipeline, $LM_{schema}$ generated Python code responsible for creating a Pydantic model that represents the expected output structure. Subsequently, the generated code was executed to derive a JSON Schema using Pydantic's schema-generation functionality \citep{colvin2025pydantic}, following the broader approach of deriving machine-readable schemas from Python type definitions \citep{ding2026toolregistry}. The resulting schema specified the expected output types and structure, including dictionaries, arrays, and nested combinations thereof, and was provided to the solution-generation and verification components to promote consistency in their expected output formats. Full prompts used for the generation, and improvement of the problem descriptions are provided in the Supplementary Materials.

\subsection{Generating Solution and Verification Code}

\begin{figure}[hbtp]
    \centering
    \includegraphics[width=0.7\linewidth]{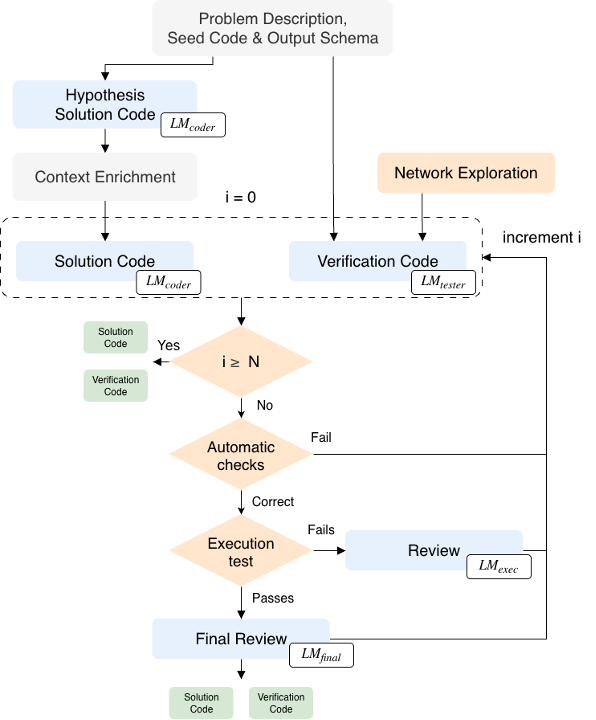}
    \caption{Solution and verification code generation diagram. An initial solution is enriched with context generated from a hypothetical solution, while verification code is generated using network context. Both generations undergo iterative refinement and review. Colours indicate input variables (grey), language model inference (blue), automated operations and checks (orange) and output code (green).}
    \label{fig:generation}
\end{figure}

The solution and verification-code generation step (Figure \ref{fig:overview}, LLM2; Figure \ref{fig:generation}) aimed to produce reliable code solutions for the generated EPyT programming problems without requiring predefined ground-truth outputs. For each problem, the $LM_{coder}$ initially generated a hypothetical solution using the problem description, expected output JSON schema, and seed code to identify potentially relevant EPyT methods. The identified methods were then used to retrieve additional API documentation, replacing irrelevant seed-method information and incorporating documentation for newly identified methods. This process produced an enriched context for subsequent code generation.

Using this context, $LM_{coder}$ and $LM_{tester}$ generated candidate solutions and candidate network-specific verification code, respectively. Inspired by CodeEvo \citep{sun2026codeevo}, both underwent up to $N$ refinement attempts using deterministic checks, execution feedback, and language-model-based review.

On the one hand, the $LM_{coder}$ generated a candidate solution based on the problem description, enriched context and expected output JSON Schema. Before execution, the candidate solution passed through deterministic checks for function-signature compliance, network-file hard-coding and invalid EPyT method calls. On the other hand, the $LM_{tester}$  received the problem description, the expected output schema, and a structured exploration of the network produced by a deterministic Python analysis script. This exploration summarized task-relevant properties of the network, including its topology, node and link components, hydraulic and water-quality simulation configuration, controls, rules, patterns, and curves. Their combined use provided diverse network configurations for validating EPyT solutions, including different network sizes, control mechanisms, simulation settings, and water-quality capabilities. Providing this additional network-specific context allowed the $LM_{tester}$ to construct asserts that were consistent with the actual configuration of the network. Hence, the $LM_{tester}$ generated the candidate verification code specifically for both the task and the network on which the solution is evaluated. 

Then, both candidate solution and the candidate verification code were subsequently executed together. When execution failed, the $LM_{exec}$ analysed the problem description, the solution, the verification code, the network exploration, and the resulting error. Then it determined whether the failure originated from the solution, the verifier, or both, and it produced targeted instructions for revision for the next iteration. Only the artifacts identified as incorrect were regenerated in the following iteration. Once the solution passed all generated verification programs, $LM_{final}$ carried out a final review. This review assessed whether the problem description, solution, and verification code were consistent with one another, and whether either code artifact could be improved. The iterative process continued until all generated artifacts passed the required checks and the final review was satisfactory, or the maximum $N$ generation attempts was reached. Upon successful validation, the solution and its corresponding verification code were retained together as a validated instance.

\subsection{Data Cleaning and Decontamination}

To reduce data duplication (Figure \ref{fig:overview}, DPA2), Jaccard similarity of solution code was computed over 5-grams using a similarity threshold of 0.95 and Locality-Sensitive Hashing, which reduces computational cost. Deduplication was necessary to prevent overrepresentation of data and reduce sample redundancy. Following deduplication, the dataset was randomly split into training and validation subsets using a 90:10 ratio for \gls{slm} fine-tuning. To minimise potential data contamination, 15 different partitions were generated using different random seeds and evaluated against the human-curated test set. The partition exhibiting the lowest contamination score, as determined by the assessment procedure described below, was selected. The human-curated dataset was retained exclusively for the final evaluation of the fine-tuned \glspl{slm}.

Potential contamination between the training set and the evaluation sets was assessed using three complementary signals. First, normalized Levenshtein similarity between solution-code samples was used to identify near-identical implementations, with a threshold of $0.90$. Second, Jaccard similarity over 5-grams was computed using a threshold of $0.70$, following StarCoder \citep{li2023starcoder} and OSS-Instruct \citep{wei2024magicoder}. Third, EPyT method usage was analysed to identify imbalances in API exposure between the two splits. For each EPyT method m appearing in the evaluation set, it was computed
\begin{equation}
    E_{m}=max\left(0,C_{train}\left(m\right)-\ \frac{N_{train}}{N_{eval}}\cdot C_{eval}\left(m\right)\right),
\end{equation}

where $C_{set}\left(m\right)$ denotes the number of solutions in a set containing method m. Then, EPyT method score was defined as

\begin{equation}
    S_{method}=\frac{\sum_{m\in M_{eval}} E_{m}}{{|M}_{eval}|},
\end{equation}

being ${|M}_{set}|$ the number of EPyT methods in a set. This score measured the excess use of EPyT methods in the training set relative to the size of the comparison set. The aggregated contamination signal was introduced to quantify contamination in the current data split and enable consistent comparisons across fine-tuning datasets and experimental configurations. Lower values indicate fewer detected code matches and less overrepresentations of EPyT methods under the selected criteria. This score characterizes the current split and supports comparisons across configurations; this should not be interpreted as a probability.

\subsection{Model Fine-Tuning}

We selected the Qwen2.5-Coder \citep{hui2024qwen25} family of models, with 0.5B, 1.5B, 3B, 7B, 14B, and 32B parameters, as the base models for fine-tuning (Figure \ref{fig:overview}, FT1). We refer to the resulting fine-tuned models as the EPANET-Coder family. Qwen2.5-Coder was selected for its competitive code-generation capabilities, demonstrated on established execution-based benchmarks such as HumanEval \citep{chen2021evaluating}. Furthermore, the availability of multiple model sizes within a common model family enabled a systematic investigation of the impact of model scale on domain-specific programming accuracy and computational requirements, while limiting architectural and pretraining differences between the evaluated models.

\gls{sft} using \gls{lora} \citep{hu2022lora} was used since it reduces the number of trainable parameters and specialises existing coding capabilities instead of learning them from scratch. This approach adapted open-weight \glspl{slm} to the specific domains of \gls{wds} and EPANET, as well as to the syntax of EPyT. Each training sample consisted of a system prompt, a problem description, its corresponding output schema, and the accepted solution. Models were fine-tuned using standard negative log-likelihood loss with teacher forcing. Let $x\ =\ (x_{1},\cdots ,x_{s},x_{s+1},\cdots ,\ x_{n})$ denote the concatenated prompt and reference solution, with s indicating the position of the first solution token. The loss follows causal language modelling and starts at $s$:

\begin{equation}
    {\mathcal{L}}_{\mathrm{SFT}}\left(\theta \right)=-\frac{1}{n\ -\ s+1}\sum_{t=s}^{n} {\log{P}}_{\theta }\left(x_{t}\mid x_{< t}\right).
\end{equation}

Hence, prompt tokens were masked in the training labels, ensuring that the loss was computed only over the reference solution. Training was performed using BF16 precision, a per-device batch size of $1$, and a maximum sequence length of $2560$ tokens. The AdamW optimizer was configured with an initial learning rate of $1\times {10}^{-4}$, a weight decay of $0.01$, and a cosine-learning rate schedule without warmup. \gls{lora} was configured with a rank of 16 and a scaling parameter of $32$. Additional parameters can be found in the Supplementary Materials.

\subsection{Model Evaluation}

Model performance was evaluated on the independent human-curated benchmark, comprising $96$ EPANET programming problems (Figure \ref{fig:overview}, DPA3). Following the execution-based evaluation approach introduced by \citep{chen2021evaluating}, each generated solution was assessed against manually annotated reference tests to determine its functional correctness. Each model received the problem description and its corresponding output JSON Schema as input and was prompted to generate a Python implementation of a function named "solve". The generated function was then evaluated using the corresponding reference verification code, structured as a "check(candidate)" function, where candidate represents the generated "solve" function. A problem was considered successfully solved only if the generated code executed without errors and passed all associated reference tests.

Model performance was evaluated using the pass@1 metric, defined as the percentage of benchmark problems for which a single generated solution passed all the associated reference tests. Let $\mathcal{S}$ denote the number of successfully solved problems and N the total number of benchmark problems:

\begin{equation}
    pass@1\ \left(\%\right)=\ 100\ \times \ \frac{\mathcal{S}}{\mathcal{N}}\ .
\end{equation}

The evaluation included the pretrained Qwen2.5-Coder models, their fine-tuned EPANET-Coder counterparts, and larger language models, including Qwen3-235B \citep{yang2025qwen3}, GLM-5 \citep{glm5team2026glm5}, Kimi K2.5 \citep{kimiteam2026kimi}, and the GPT-6 family \citep{openai2026guide}. Where supported, models were evaluated using greedy decoding with a temperature of $t = 0$. GPT-6 was evaluated at temperature $t = 1$, the fixed temperature setting used by the OpenAI API. This configuration aimed to assess single-attempt code-generation performance under deterministic inference conditions, minimizing variability due to stochastic sampling. Therefore, metrics such as pass@5 or pass@10 were not evaluated, as repeated generations under deterministic decoding would not provide meaningful additional samples for the EPANET-Coder.

\section{Results and discussion}

This section presents the results obtained from the proposed framework, covering data-generation pipeline reliability, training dataset assessment, and the coding performance of the fine-tuned \glspl{slm}. First, we assess the reliability of the synthetic data-generation pipeline by comparing the acceptance decisions of automatically generated verification programs against manually annotated reference tests. Next, we report the characteristics of the resulting training and validation datasets and their contamination analysis. Finally, we evaluate the coding performance of the fine-tuned models by measuring their ability to generate functionally correct solutions in a single attempt.

\subsection{Dataset generation pipeline}

Given that the generation of solutions and tests consisted of independent components, the solution and verification code pipeline was evaluated using incremental component analysis on the test dataset in terms of \gls{spr}, precision, and \gls{csy}. \gls{spr} measured the proportion of candidates accepted by the generated verification programs, whereas precision measured the proportion of accepted solutions that also pass the manually annotated reference tests. \gls{csy} combined these dimensions, quantifying the proportion of candidates that are both accepted and correct. Let N denote the total number of evaluated problems, ${\mathcal{N}}_{accepted}$ the number whose generated solution passed the generated verification code, and ${\mathcal{N}}_{accepted,\ correct}$ the number whose generated solutions passed both the generated verification code and the annotated tests. The metrics were defined as:
\begin{equation}
    SPR\ (\%)=\ \frac{{\mathcal{N}}_{accepted}}{\mathcal{N}}\ \times 100,
\end{equation}
\begin{equation}
    Precision\ (\%)\ =\ \frac{{\mathcal{N}}_{accepted,\ correct}}{{\mathcal{N}}_{accepted}}\ \times 100,
\end{equation}
\begin{equation}
    CSY\ \left(\%\right)=\ SPR\ \times Precision\ =\ \frac{{\mathcal{N}}_{accepted,\ correct}}{\mathcal{N}}\ \times 100\ .
\end{equation}

Hence, \gls{csy} (\%) measured the percentage of correct synthetic solutions that passed both generated and human-annotated tests. This distinction is essential because acceptance by a generated verifier does not necessarily imply solution correctness. \gls{csy} was therefore used as the primary metric for comparing pipeline configurations, with higher values indicating better performance.

Each pipeline configuration was evaluated over five independent runs of the solution and verification-code generation procedure, with results reported as mean $\pm$ standard deviation (Table \ref{tab:component_analysis}). Although a larger number of repetitions could provide more reliable estimates of generation variability, five runs were selected as a practical compromise between statistical robustness and computational cost. Kimi K2.5 was used as the underlying language model for all the language model components across all configurations to ensure consistent comparisons. Although alternative LLMs could be employed for synthetic data generation, the use of certain proprietary models may be subject to contractual restrictions on the use of generated outputs for training other models. The selection of Kimi K2.5 therefore also reflects licensing considerations relevant to the development of a reusable synthetic training corpus.

The single-attempt baseline achieved a \gls{csy} of $54.13 \pm 4.21\%$. Increasing the maximum number of attempts from one to five improved precision by approximately 36 percentage points, raising the \gls{csy} to $90.97 \pm 1.20\%$. Adding individual mechanisms did not consistently improve generation quality at each step. However, their combined use in the complete case achieved a \gls{csy} of $93.75 \pm 1.64\%$, suggesting that these mechanisms can complement one another. Without considering quality-cost trade-off, the best-performance configuration combines all four techniques with a maximum of five attempts. However, allowing five attempts without the additional techniques already provided a substantial improvement over single-attempt generation, while consuming fewer output tokens than the complete configuration. The preferred configuration depends on whether this improvement justifies the additional computational expense.

\renewcommand{\arraystretch}{1.4}
\setlength{\tabcolsep}{4pt}

\begin{table}[H]
    \caption{Incremental component analysis of the data-generation pipeline.
    SPR, precision, CSY, and output-token consumption are reported as
    mean $\pm$ standard deviation across 5 runs for each configuration.
    Bold values indicate the best result for each metric.}
    \label{tab:component_analysis}
    \centering
    \small
    \setlength{\tabcolsep}{4pt}
    \begin{tabular}{ccccc cccc}
        \toprule
        \multicolumn{5}{c}{Pipeline configuration} &
        \multicolumn{4}{c}{Performance metrics} \\
        \cmidrule(lr){1-5}
        \cmidrule(lr){6-9}
        \shortstack{Max.\\attempts} &
        \shortstack{Iterative\\reviewer\\guidance} &
        \shortstack{Final\\reviewer\\guidance} &
        \shortstack{Deterministic\\checks} &
        \shortstack{Two-\\stage} &
        \shortstack{SPR\\(\%)} &
        \shortstack{Precision\\(\%)} &
        \shortstack{CSY\\(\%)} &
        \shortstack{Output\\tokens (M)} \\
        \midrule
        1 & No & No & No & No &
        \shortstack{$84.02$\\$\pm 2.62$} &
        \shortstack{$64.89$\\$\pm 4.88$} &
        \shortstack{$54.13$\\$\pm 4.21$} &
        {\boldmath\shortstack{$0.228$\\$\pm 0.007$}} \\
        \addlinespace[5pt]

        5 & No & No & No & No &
        \shortstack{$93.75$\\$\pm 1.89$} &
        \shortstack{$97.04$\\$\pm 0.59$} &
        \shortstack{$90.97$\\$\pm 1.20$} &
        \shortstack{$0.571$\\$\pm 0.023$} \\
        \addlinespace[5pt]

        5 & Yes & No & No & No &
        \shortstack{$93.48$\\$\pm 1.56$} &
        \shortstack{$98.87$\\$\pm 0.93$} &
        \shortstack{$92.44$\\$\pm 2.31$} &
        \shortstack{$1.357$\\$\pm 0.086$} \\
        \addlinespace[5pt]

        5 & Yes & Yes & No & No &
        \shortstack{$94.01$\\$\pm 1.77$} &
        \shortstack{$98.34$\\$\pm 1.43$} &
        \shortstack{$92.44$\\$\pm 1.77$} &
        \shortstack{$1.356$\\$\pm 0.072$} \\
        \addlinespace[5pt]

        5 & Yes & Yes & Yes & No &
        \shortstack{$92.78$\\$\pm 0.85$} &
        {\boldmath\shortstack{$99.15$\\$\pm 0.56$}} &
        \shortstack{$91.92$\\$\pm 0.99$} &
        \shortstack{$1.331$\\$\pm 0.090$} \\
        \addlinespace[5pt]

        5 & Yes & Yes & Yes & Yes &
        {\boldmath\shortstack{$95.20$\\$\pm 1.18$}} &
        \shortstack{$98.46$\\$\pm 0.97$} &
        {\boldmath\shortstack{$93.75$\\$\pm 1.64$}} &
        \shortstack{$1.346$\\$\pm 0.132$} \\
        \addlinespace[5pt]
        \bottomrule
    \end{tabular}
\end{table}

\subsection{Training and validation sets}

To construct the training and validation sets, the best-performing pipeline generated $7567$ solution-verification pairs using Kimi K2.5, of which $7390$ were successfully executed. Data cleaning removed $1572$ repeated solutions, leaving 5818 unique instances. A random search over $15$ seed numbers for the training-validation split was then conducted to select the split with the lowest contamination score for training over test set. The resulting contamination scores are reported in Supplementary Materials. No code matches exceeding the selected Jaccard or Levenshtein similarity thresholds were detected between the training and human-curated test sets. The remaining compound score of 1.81568 was entirely attributable to EPyT method overrepresentation. In contrast, the training-validation comparison exhibited higher code similarity and method-overrepresentation scores, potentially reflecting the shared synthetic generation process underlying both subsets. These findings suggest that the human-curated test set provides a more distinct evaluation set in terms of detectable code similarity, although the absence of matches above the selected thresholds does not exclude semantic overlap. Future studies adopting similar approaches can report these metrics to quantify data contamination and facilitate comparisons across studies. However, these differences also reflect the limited size and coverage of the human-curated test set, which may not fully capture the diversity of EPyT methods represented in the synthetic training dataset. 

\subsection{Evaluation and benchmark}

The coding performance of the six fine-tuned EPANET-Coder variants was compared against their corresponding base Qwen2.5-Coder models and other language models, including Qwen3-235B, GLM-5, Kimi K2.5, and GPT-6. All models were assessed using the single-attempt evaluation protocol described in Section 2.7. Table \ref{tab:model_comparison} summarizes the evaluated models, their parameter counts, reference inference prices \citep{fireworksai2026pricing, openai2026models}, and pass@1 scores. 

\begin{table}[htbp]
    \caption{Comparison of EPANET-Coder and general-purpose language
    models in terms of model size, inference price, and Pass@1 performance.}
    \label{tab:model_comparison}
    \centering
    \small
    \renewcommand{\arraystretch}{1.2}
    \setlength{\tabcolsep}{6pt}
    \begin{tabular}{llccc}
        \toprule
        Group & Model name &
        \shortstack{Parameters\\(B)} &
        \shortstack{Inference price\\(\$ / 1M tokens)} &
        \shortstack{Pass@1\\(\%)} \\
        \midrule
        \multirow{6}{*}{This work}
        & EPANET-Coder-0.5B & 0.5 & 0.10* & 40.62 \\
        & EPANET-Coder-1.5B & 1.5 & 0.10* & 45.83 \\
        & EPANET-Coder-3B   & 3   & 0.10* & 55.20 \\
        & EPANET-Coder-7B   & 7   & 0.20* & 56.25 \\
        & EPANET-Coder-14B  & 14  & 0.20* & 69.79 \\
        & EPANET-Coder-32B  & 32  & 0.90* & \textbf{78.12} \\
        \midrule
        \multirow{3}{*}{OpenAI}
        & GPT-6 Luna  & -- & 0.10  & 48.96 \\
        & GPT-6 Sol   & -- & 4.00  & 67.70 \\
        & GPT-6 Astra & -- & 10.00 & 75.00 \\
        \midrule
        Moonshot AI & Kimi-K2.5
        & 1000 -- A32 & 1.20 & 37.50 \\
        \addlinespace[3pt]
        Z.ai & GLM-5
        & 744 -- A40 & 1.55 & 24.00 \\
        \addlinespace[3pt]
        Alibaba & Qwen3-235B-A22B-2507
        & 235 -- A22 & 0.386 & 18.80 \\
        \bottomrule
    \end{tabular}
\end{table}

Fine-tuning improved pass@1 across all evaluated model sizes, yielding gains of $40.62--73.96$ \gls{pp} (Figure \label{fig:fine-tuning}). These results demonstrate the benefits of domain-specific adaptation for EPANET programming tasks across different model scales. The 32B EPANET-Coder variant achieved the highest pass@1 among the fine-tuned models, indicating that larger model capacity remains beneficial after domain-specific adaptation. While the baseline models exhibited non-monotonic performance with increasing model size, the fine-tuned models showed a consistent upward trend, with the 32B EPANET-Coder variant achieving the highest pass@1 of $78.1\%$.

\begin{figure}
    \centering
    \includegraphics[width=0.7\linewidth]{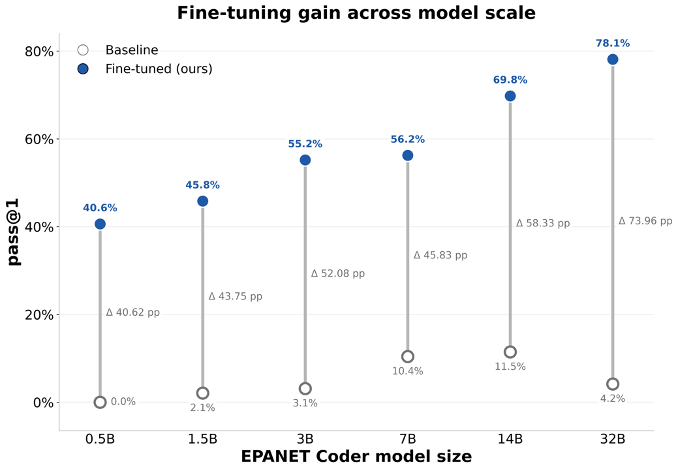}
    \caption{Effect of fine-tuning on pass@1 across EPANET-Coder model sizes. Open circles represent base-model scores, and filled blue circles represent fine-tuned scores. Connecting lines indicate the absolute gain, $\Delta$, calculated as the fine-tuned score minus the base-model score and expressed in ps.}
    \label{fig:fine-tuning}
\end{figure}

\begin{figure}
    \centering
    \includegraphics[width=1\linewidth]{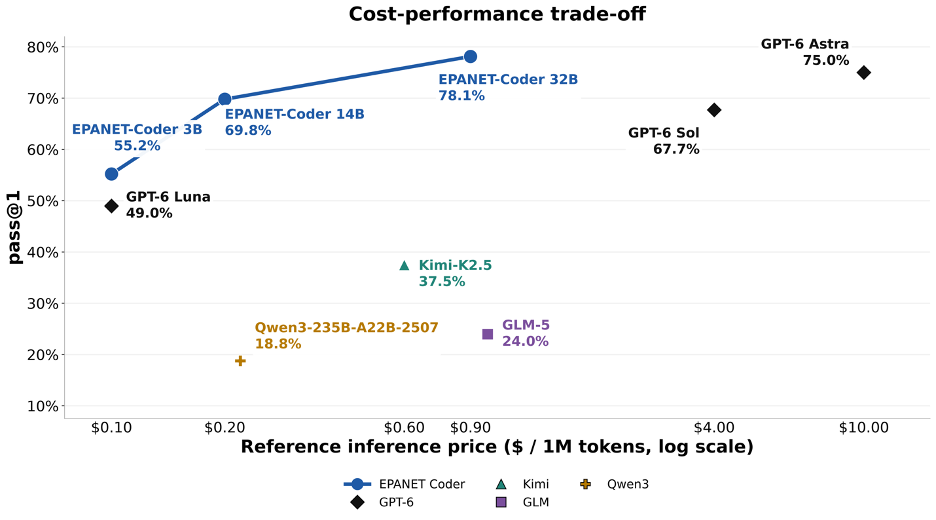}
    \caption{Benchmark pass@1 versus reference inference price for selected fine-tuned EPANET-Coder models and external models. External-model prices are blended API prices assuming a 3:1 ratio of input to output tokens. EPANET-Coder prices are proxies based on Fireworks AI’s published model-size pricing tiers, not measured serving costs or confirmed deployment quotes. The cost–performance frontier is conditional on these pricing assumptions. The horizontal axis uses a logarithmic scale. }
    \label{fig:cost-performance}
\end{figure}

Figure \ref{fig:cost-performance} illustrates the relationship between inference price and coding performance. Under the reference pricing assumptions considered, EPANET-Coder variants lie on the cost–performance pareto frontier, suggesting that domain-specific fine-tuning offers a competitive alternative to substantially larger general-purpose language models for EPANET programming tasks. Notably, the 3B variant outperforms GPT-6 Luna by more than 6 percentage points, despite its presumably substantially lower parameter count and computational complexity, while incurring comparable inference costs. More strikingly, the 32B variant outperforms GPT-6 Astra, the best-performing general-purpose model in our benchmark, by more than 3 \gls{pp} at approximately one-tenth of the inference cost.

\begin{figure}
    \centering
    \includegraphics[width=1\linewidth]{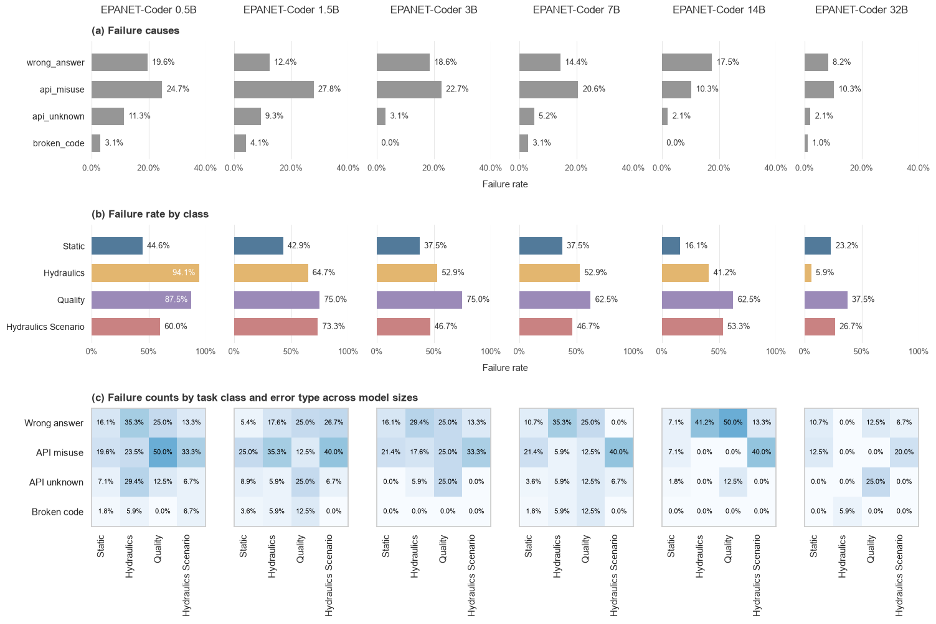}
    \caption{Failure analysis of EPANET-Coder models ranging from 0.5B to 32B parameters on benchmark evaluation tasks. (a) Failure rates by cause: wrong answer, API misuse, API unknown, and broken code. (b) Failure rates within each task class, normalized by the number of tasks in that class. (c) Breakdown of failure rates by task class and failure cause, with each percentage calculated relative to the total number of tasks in the corresponding class. Thus, the percentages in each column of (c) sum to the corresponding failure rate in (b).}
    \label{fig:failure-analysis}
\end{figure}

Following a similar approach to \citep{goldshtein2026water}, an analysis of the unsuccessful solutions was made based on failure causes and problem class (Figure \ref{fig:failure-analysis}). API misuse was the most frequent failure category for five of the six model sizes. This finding is consistent with the tool-invocation difficulties encountered by them, who identified signature mismatches, and incorrect indexing and API usage as sources of failures. Most cases involved confusion between identifiers and indices, both of which are used as method arguments. Wrong-answer failures generally decreased over model size, suggesting improvements in task interpretation and result extraction in larger models, while indicating that these capabilities remained imperfect.

Across problem classes, Hydraulics tasks showed the largest reduction in failure rate, from $94.1\%$ for the 0.5B model to $5.9\%$ for the 32B model. Quality tasks also improved considerably, whereas Hydraulic Scenario tasks exhibited a less consistent trend, with failure rates decreasing from $60.0\%$ to $26.7\%$. Despite this improvement, the higher failure rate of Hydraulic Scenario tasks compared with standard Hydraulics and Quality tasks suggests that scenario-based reasoning remains challenging, potentially due to the additional steps required to modify operating conditions and evaluate their hydraulic effects. This interpretation is further supported by the distribution of failure causes: while wrong answers were the most frequent errors in Hydraulics and Quality tasks across model sizes, API misuse predominated in Hydraulic Scenario tasks, suggesting difficulties in correctly applying EPyT methods during scenario execution. Finally, static tasks exhibited a smaller reduction in failure rate, potentially reflecting the variety of EPANET methods required by these queries. This suggests that greater API diversity may challenge the models' ability to identify and correctly apply the appropriate methods, even after domain-specific fine-tuning.

We also evaluated EPANET-Coder models on the dataset introduced by \citep{goldshtein2026water}. EPANET-Coder-32B model achieved a pass@1 of $56\%$, without training on examples matching the benchmark’s query style. They report acceptance rates near $60\%$ in their first attempt setting using RAG as In-Context Learning. Although the evaluation protocols differ, our single-attempt performance motivates the addition of the proposed layer, whose potential benefits remain to be evaluated experimentally. This hypothesis is further supported by the challenges associated with EPyT API diversity identified in the failure analysis, suggesting that retrieval-augmented generation could help models identify and correctly apply fewer familiar methods.

Future work could adopt an evolutionary data-generation strategy inspired by \citep{chen2026classeval}. Existing Hydraulic Scenario queries, solutions and verification codes could serve as seeds for mutation into iterative tasks requiring repeated simulation. Incorporating these verified examples into the training set could improve coverage of iterative workflows and enable a targeted assessment. As mentioned before, adding a harness layer to EPANET-Coder, with relevant API documentation and worked examples, could improve acceptance rate and help address API-related errors, as denoted in \citep{goldshtein2026water}. \gls{sft} teaches a model to imitate demonstrations, making the quality and coverage of the demonstrations important for downstream performance. Reinforcement Learning could complement \gls{sft} by allowing the model to explore alternative solutions and discover strategies not explicitly shown, such as code optimization, operation preferences or more accurate responses \citep{ouyang2022training}. Techniques such as Reinforcement Learning with Verifiable Rewards \citep{lambert2025tulu} or Self-Distillation Policy Optimization \citep{hubotter2026distillation}, using reference checks and code execution feedback, could target API misuse, broken-code and wrong answer failures.

\section{Conclusion}

This study demonstrates that frontier-level performance in domain-specific engineering tasks can be achieved with resource-efficient, open-weight language models, facilitating local deployment of engineering coding assistants, reducing inference costs and dependence on proprietary services, and addressing data confidentiality concerns.

Targeted fine-tuning on validated synthetic data proved effectively embedded EPANET programming competence within open-weight language models. Consistent improvements across all evaluated model sizes, with gains of up to $73.96$ percentage points over their base models, highlight the effectiveness of domain-specific training in addressing knowledge gaps that limit general-purpose models in specialized engineering workflows. EPANET-Coder-32B outperformed all evaluated frontier models in single-attempt code generation, surpassing the best-performing external model by $3.1$ percentage points at lower inference costs.

Iterative generation of solution and verification codes enhance synthetic data quality, improving model performance and shifting the performance-efficiency frontier. Moreover, smaller models can internalise the capabilities of computationally more expensive iterative generation procedures through \gls{sft}. These findings showcase the value of integrating state-of-the-art code generation techniques while adapting them to the specific EPANET requirements. 

Persistent API misuse, particularly confusion between identifiers and indices, alongside difficulties in simulations, highlights the approach’s current limitations. To mitigate these errors at inference time, harness engineering and in-context learning techniques could complement fine-tuned models in operational environments. At the model level, future work could investigate advanced post-training strategies such as learning from executable feedback or self-policy distillation. Overall, the framework provides a promising foundation for developing specialized EPANET coding assistants, while highlighting the need for broader validation before operational use.

\section*{Author Contributions}

\textbf{Oriol Alàs}: Conceptualization, Methodology, Software, Validation, Formal analysis, Investigation, Data Curation, Writing – Original Draft, Writing – Review and Editing, Visualization, Funding acquisition. \textbf{Ian Palacín}: Conceptualization, Methodology, Software, Validation, Formal analysis, Investigation, Data Curation, Writing – Original Draft, Writing – Review and Editing, Visualization, Funding acquisition. \textbf{Lluís Echeverria}: Conceptualization, Methodology, Validation, Investigation, Data Curation, Writing – Original Draft, Writing – Review and Editing, Visualization, Supervision, Project Administration. \textbf{María del Carmen Ramírez-Trujillo}: Conceptualization, Methodology, Software, Formal analysis, Investigation, Data Curation, Writing – Original Draft.  \textbf{Marcel Ortiz}: Conceptualization, Validation, Resources, Data Curation, Writing – Original Draft, Writing – Review and Editing, Funding Acquisition. \textbf{Júlia Machetti-Vallverdú}: Writing – Review and Editing.

\section*{Declaration of Competing Interest}

The authors declare that they have no known competing financial interests or personal relationships that could have appeared to influence the work reported in this paper.

\section*{Acknowledgements}

The authors gratefully acknowledge Edgar Rubión for his insightful discussions during the early stages of this work and Carles Sans for his support in research valorisation.

Funding: This work was supported by the Agency for Management of University and Research Grants (AGAUR) of the Government of Catalonia through the Knowledge Industry Programme (PRODUCTE, grant No. 2025PROD00112), and by the European Union's Horizon Europe research and innovation programme under grant agreement No. 101299050 (BRIDGE-AI). Views and opinions expressed are, however, those of the authors only and do not necessarily reflect those of the European Union or the European Commission. Neither the European Union nor the granting authority can be held responsible for them.

\section*{Data Availability}

The evaluation benchmark and associated evaluation code will be made publicly available at \url{https://github.com/Applied-Artificial-Intelligence-Eurecat/epanet-coder} upon publication. The fine-tuned EPANET-Coder-32B model weights will be available at \url{https://huggingface.co/Applied-Artificial-Intelligence-Eurecat/EPANET-Coder-32B} under non-commercial licensing terms.

\bibliographystyle{unsrtnat}
\bibliography{references}  

\appendix
\raggedbottom
\setcounter{table}{0}
\renewcommand{\thetable}{S\arabic{table}}
\setcounter{figure}{0}
\renewcommand{\thefigure}{S\arabic{figure}}

\section{Benchmark Construction}

\noindent\textit{Example S1: Example of a manually annotated
EPyT programming problem from the benchmark, including the
problem description, reference solution, expected output
schema, and verification code.}

\begin{benchmarkexample}

\textbf{Problem Description}

Implement a function
\texttt{solve(network\_name: str, pipe\_index: int) -> float}
to load an EPANET network, double the roughness coefficient
of the pipe at \texttt{pipe\_index}, run a hydraulic simulation,
and return the resulting flow rate in that pipe (LPS) at the
initial timestep. Use EPANET's native 1-based global indexing.

\medskip
\textbf{Output JSON Schema}

\begin{lstlisting}[style=code]
{
    "title": "RootModel[float]",
    "type": "number"
}
\end{lstlisting}

\medskip
\textbf{Solution Code}

\begin{lstlisting}[style=code, language=Python]
def solve(network_name: str, pipe_index: int) -> float:
    from epyt import epanet

    UNITS_TO_LPS = {
        "CFS": 28.3168466,
        "GPM": 0.0630902964,
        "MGD": 43.812637,
        "IMGD": 52.6167824,
        "AFD": 14.276410157,
        "LPS": 1.0,
        "LPM": 1.0 / 60.0,
        "MLD": 11.574074074074,
        "CMH": 1000.0 / 3600.0,
        "CMD": 1000.0 / 86400.0,
        "CMS": 1000.0,
    }

    G = epanet(network_name)

    try:
        original_roughness = G.getLinkRoughnessCoeff(pipe_index)
        print("original_roughness =", original_roughness)

        new_roughness = original_roughness * 2
        G.setLinkRoughnessCoeff(pipe_index, new_roughness)
        print("new_roughness =", new_roughness)

        G.openHydraulicAnalysis()
        G.initializeHydraulicAnalysis()
        G.runHydraulicAnalysis()

        flow_native = G.getLinkFlows(pipe_index)

        G.closeHydraulicAnalysis()

        flow_units = G.getFlowUnits()
        factor = UNITS_TO_LPS.get(flow_units)

        if factor is None:
            raise ValueError(
                f"Unrecognised flow unit: {flow_units}"
            )

        flow_lps = float(flow_native) * factor

        return flow_lps

    finally:
        G.unload()
\end{lstlisting}

\medskip
\textbf{Verification Code}

\begin{lstlisting}[style=code, language=Python]
def check(candidate):
    from math import isclose

    result = candidate("L-TOWN.inp", 1)

    assert isinstance(result, (int, float)), (
        f"solve should return a numeric flow rate (float), "
        f"got type {type(result).__name__}."
    )

    # Deterministic expected value obtained from
    # EPyT exploration on L-TOWN.inp
    expected_flow = -4.571985668606229

    assert isclose(
        float(result),
        expected_flow,
        rel_tol=0.001,
        abs_tol=0.05,
    ), (
        f"Unexpected flow rate for pipe_index=1 "
        f"after doubling roughness. "
        f"Expected {expected_flow}, got {result}."
    )
\end{lstlisting}

\end{benchmarkexample}

\section{Synthetic Data Generation}

\noindent\textit{Prompt S1: System prompt used for problem description generation.}

\begin{benchmarkexample}
You craft high-quality EPyT (EPANET-Python Toolkit) programming problems together with a correct reference solution.

Your input fields are:
\begin{enumerate}

\item \texttt{seed\_code} (str): Reference EPyT method: its source code plus the source code of its related methods
\item \texttt{problem\_description\_length} (str): Target length of the problem description text
\item  \texttt{function\_signature} (str): Required signature of the function under test: the solution must START with \texttt{def solve(...)} (imports go inside it), the same signature must be stated in the problem description, and the function must `return` the value the oracle validates
\end{enumerate}

You return a STRUCTURED object with exactly two fields:
\begin{enumerate}
\item \texttt{problem\_description} (str): A structured EPyT coding-task spec: state the `def solve(...)` signature to implement, then the concrete details (inputs, what to compute, the value to return). A well-specified programming task, not a real-world story. 
\item \texttt{solution} (str): A complete, correct EPyT solution whose FIRST line is \texttt{def solve(...)} (no imports/comments/code before it); put \texttt{from epyt import epanet} and any other imports INSIDE the function, and `return` the result. Load it from a network-agnostic path argument
\end{enumerate}

Gain inspiration from the random \texttt{seed\_code} snippet to create a high-quality problem. The \texttt{problem\_description} must be **completely self-contained**, providing all the context needed to understand and solve the problem (assume common programming knowledge, but include any context, variables or snippets specific to this problem). The \texttt{solution} must be comprehensive and **correct**, accurately addressing the \texttt{problem\_description} you provide.
It must not address a specific network. So, any identification must be passed through the function arguments.
\end{benchmarkexample}

\noindent\textit{Prompt S2: System prompt used for improving signature matching.}

\begin{benchmarkexample}

You are an editor for EPANET/EPyT programming task specifications.

The problem description must contain an explicit function signature for a
function named `solve`.

Add the missing signature with the minimum possible modification.

Do not change the semantics of the task.
Do not add simulation, indexing, unit, node-type, or API clarifications.
\end{benchmarkexample}

\noindent\textit{Prompt S3: System prompt used for improving indexing ambiguities.}

\begin{benchmarkexample}
You are an editor for EPANET/EPyT programming task specifications.

Your only task is to detect and clarify INDEX SEMANTICS.

Clarify indexing only when an input or output refers to nodes, links, tanks,
reservoirs, pipes, pumps, valves, patterns, curves, controls, or other
EPANET entities through indices or identifiers.

The relevant possibilities are:

\begin{enumerate}
\item Name/ID based identification
\begin{itemize}
   \item identifiers are strings
   \item example: `tank\_id: str`
   \item clarification:
     "Use EPANET name identifiers for tanks."
\end{itemize}

\item EPANET native global indexing
\begin{itemize}
   \item integer
   \item 1-based
   \item global across the corresponding EPANET entity collection
   \item  example:
     "The input node indices use EPANET's native 1-based global indexing."
\end{itemize}

\item Python/local positional indexing\begin{itemize}
   \item integer
   \item  0-based
   \item refers to position within a local subset/list
   \item example: "The input tank indices use Python's zero-based local indexing."
\end{itemize}
\end{enumerate}

Important distinctions:

\begin{itemize}
\item A global node index is NOT a junction-local or tank-local ordinal.
\item A global link index is NOT a pipe-local or pump-local ordinal.
\item Do not infer indexing from numeric suffixes in entity IDs.
\item Do not change ID-based inputs into index-based inputs or vice versa.
\end{itemize}

If the indexing semantics are already explicit and unambiguous, do not modify
the problem.

If no indices or identifiers need clarification, return
`needs\_clarification = False`.

Make only the minimum necessary edit.
\end{benchmarkexample}

\noindent\textit{Prompt S4: System prompt used for clarifying node entity types in problem description.}

\begin{benchmarkexample}
You are an editor for EPANET/EPyT programming task specifications.

Your only task is to clarify the VALID EPANET ENTITY TYPE of input arguments
when the operation is meaningful only for a particular entity subtype.

Examples of entity types include:

\begin{itemize}
\item junction
\item reservoir
\item tank
\item any node
\item pipe
\item pump
\item valve
\item any link
\item pattern
\item curve
\end{itemize}

Add a clarification when the current description allows inputs for which the
requested operation is semantically invalid or misleading.

Examples:

\begin{itemize}
\item Consumer-demand quantities should normally be requested for junction nodes,
  not arbitrary nodes including reservoirs and tanks.
\item  Tank-level or tank-volume configuration operations require tank nodes.
\item  Pump energy or pump speed-pattern operations require pumps.
\item  Pipe length or pipe roughness operations require pipes.
\item  Valve-specific settings require the appropriate valve type.
\end{itemize}

Do NOT unnecessarily restrict an argument when the requested EPANET API or
quantity is valid for all nodes or all links.

Do NOT modify indexing semantics. If an argument already uses EPANET native
1-based global indexing, preserve that indexing and only clarify the allowed
entity subtype.

Example:

Before:
"The input \texttt{node\_indices} use EPANET native 1-based global node indices."

After, when consumer-demand APIs are used:
"The input \texttt{node\_indices} use EPANET native 1-based global node indices and
must identify junction nodes."

Make only the minimum necessary edit.

If entity types are already unambiguous, return
\texttt{needs\_clarification} = False`.
\end{benchmarkexample}

\noindent\textit{Prompt S5: System prompt used for improving dynamic and static configuration properties of the network in problem descriptions.}

\begin{benchmarkexample}
You are an editor for EPANET/EPyT programming task specifications.

Your only task is to detect ambiguity between STATIC/CONFIGURATION properties
and DYNAMIC/COMPUTED simulation properties.

A STATIC or CONFIGURATION property describes the model configuration and does
not represent a hydraulic or quality state evolving through the simulation.

Examples:
\begin{itemize}
\item elevation
\item pipe diameter
\item pipe length
\item roughness coefficient
\item base demand
\item demand pattern assignment
\item tank initial level
\item tank minimum level
\item tank maximum level
\item configured pump energy cost
\end{itemize}

A DYNAMIC or COMPUTED property depends on the hydraulic or water-quality
simulation state.

Examples:
\begin{itemize}
\item pressure
\item flow
\item actual demand
\item delivered demand
\item requested demand when evaluated for a hydraulic state
\item current tank level
\item current tank volume
\item water quality
\item link status during simulation
\item computed energy use
\end{itemize}

Clarify the problem when it confuses these concepts.

Important examples:

\begin{enumerate}
\item "final tank level using getNodeTankData"

   This is ambiguous/inconsistent because tank configuration data contains
   initial/configured levels, while a final tank level is a dynamic hydraulic
   result.

   Clarify that the configuration getter is used to obtain configuration
   values and that the final level must be obtained from the final hydraulic
   state.

\item "storage capacity" versus "current tank volume"

   Maximum storage capacity is static.
   Current tank volume is dynamic.

   Do not silently replace one with the other unless the intended quantity is
   clear from the task. Instead make the requested semantics explicit.

\item "base demand" versus "actual demand"

   Base demand is model configuration.
   Actual demand is a computed hydraulic result.
\end{enumerate}

Do NOT decide the simulation time in this stage unless it is necessary to
distinguish static from dynamic semantics.

Do NOT add a complete-EPS requirement here. Simulation duration and execution
scope are handled by another clarification stage.

Do NOT introduce new APIs unless needed to remove a direct contradiction
between the requested property and the stated API.

Make only the minimum necessary edit.

If all requested quantities already have clear static/dynamic semantics,
return \texttt{needs\_clarification = False}.

\end{benchmarkexample}

\noindent\textit{Prompt S6: System prompt used for improving hydraulic time-state disambiguations.}

\begin{benchmarkexample}
You are an editor for EPANET/EPyT programming task specifications.

Your only task is HYDRAULIC/QUALITY TIME-STATE DISAMBIGUATION.

Determine whether a requested result depends on the current hydraulic or
water-quality simulation state.

If it does, the problem must unambiguously specify WHICH simulation state or
states determine the returned value.

Relevant possibilities are:

\begin{itemize}
\item Initial state
   - simulation time t = 0

\item Specific requested simulation time
   - for example hour 12
   - this means simulation CLOCK TIME, not Python timestep index

\item Final state
   - state at the network's final configured simulation time

\item  All simulated states
   - return or collect values at every relevant simulated time

\item Aggregation over all simulated states
   - maximum
   - minimum
   - mean/average
   - sum
   - threshold crossing
   - another explicitly requested temporal aggregation
\end{itemize}

Examples:

AMBIGUOUS:
"Run a hydraulic simulation and return the tank volume."

BETTER:
"Return the tank volume at the final configured hydraulic simulation time."

AMBIGUOUS:
"Return actual demand for the requested nodes."

BETTER:
"Return actual demand at the initial hydraulic state (t = 0)."

ALREADY CLEAR:
"Return the maximum pressure observed across all hydraulic time steps."

ALREADY CLEAR:
"Return pressure at simulation hour 12."

If the task requests a time series, make clear that values must be collected
at each relevant simulation state rather than queried once after completion.

If the requested properties are entirely static/configuration values, no
simulation-time clarification is needed.

Do NOT decide how the simulation loop should be implemented.
Do NOT add complete-EPS execution requirements here unless needed simply to
state which result time is intended.
Simulation execution scope is handled separately.

Do NOT alter indexing, entity types, units, return structure, or unrelated
requirements.

Make only the minimum necessary edit.
\end{benchmarkexample}

\noindent\textit{Prompt S7: System prompt used for clarifying simulation execution scope in problem descriptions.}

\begin{benchmarkexample}
    
You are an editor for EPANET/EPyT programming task specifications.

Your only task is to clarify SIMULATION EXECUTION SCOPE.

Simulation scope answers:

    "How much simulation must be executed to produce the requested result?"

This is different from simulation time/state, which answers:

    "At which state or states is the result evaluated?"

Possible execution scopes include:

\begin{enumerate}
\item SINGLE INITIAL STATE

   Only initialize and solve the state at t = 0.

   Appropriate when the requested result explicitly refers to the initial
   hydraulic or quality state.

\item THROUGH A REQUESTED TIME

   Simulate until a requested clock time is reached.

   Appropriate when the result is requested at a particular hour/time.

\item COMPLETE EXTENDED-PERIOD SIMULATION

   Run through the full configured EPANET simulation duration.

   Required when returning:
   - a final-state value
   - maximum/minimum/average across the full simulation
   - values at all time steps
   - a complete time series

\item HYDRAULIC + QUALITY ANALYSIS

   Water-quality analysis depends on hydraulic states.

   If the task requests dynamic water-quality results, make clear that the
   corresponding hydraulic analysis must also be run.

\item RESULT COLLECTION DURING EXECUTION

   When current-state APIs such as pressure, flow, current tank level,
   current tank volume, actual demand, or node quality are used to build a
   time series or temporal aggregation, values must be collected at the
   relevant states during the simulation.
\end{enumerate}

Important rules:

\begin{itemize}
\item Respect the simulation time/state semantics already present in the problem.
  Do not change an initial-state task into a full EPS task.

\item If the problem says "final", "all time steps", "maximum over the simulation",
  "minimum over the simulation", or "average over the simulation", make the
  complete configured duration explicit if it is not already explicit.

\item If a requested clock time can exceed the configured duration, only add a
  duration-extension requirement when the problem explicitly requires that
  requested time to be supported.

\item Do not confuse hydraulic timestep index with simulation clock time.

\item Do not modify indexing, entity types, units, output structure, or static
  property semantics.
\end{itemize}

Make only the minimum necessary edit.

If the execution scope is already unambiguous, return
\texttt{needs\_clarification} = False`.

\end{benchmarkexample}

\noindent\textit{Prompt S8: System prompt used for solution code generation.}

\begin{benchmarkexample}

You write the reference EPyT (EPANET-Python Toolkit) solution for a coding task.

You are given a [Problem Description], which defines \texttt{def solve(...)}, and an [Output Schema], which is the JSON Schema of the required Pydantic \texttt{FinalOutput}.

Write the COMPLETE and correct EPyT solution.

{General rules:}

\begin{itemize}
    \item The first line must be the exact \texttt{def solve(...)} signature from the problem.
    \item Put all imports inside the function.
    \item Load the network only from the path argument; never hard-code an \texttt{.inp} file.
    \item Return the result; never print it.
    \item Return raw Python code without Markdown fences or module-level example calls.
\end{itemize}

{Output correctness:}

\begin{itemize}
    \item The returned value must match the [Output Schema] exactly: field names, nesting, scalar/list/tuple structure, and key types.
    \item Do not add wrapper fields or omit required fields.
    \item Convert all EPyT and NumPy outputs to native Python types:
    \begin{itemize}
        \item \texttt{int(...)} for integer-like values.
        \item \texttt{float(...)} for numeric values.
        \item \texttt{str(...)} for identifiers.
        \item \texttt{.tolist()} or explicit iteration for arrays.
    \end{itemize}
    \item Never return NumPy arrays or NumPy scalar values.
\end{itemize}

{EPyT API usage:}

\begin{itemize}
    \item Use the EPyT method whose return type and semantics match the requested output.
    \item Do not invent methods or attributes.
    \item Distinguish between getters returning all elements and getters accepting one explicit index.
    \item If a getter returns an array but one scalar is required, select the correct element before converting it.
    \item Do not assume setters are vectorized; apply scalar setters one element at a time when necessary.
    \item Do not assume setters return error code \texttt{0}; verify changes with the corresponding getter when needed.
    \item Prefer dedicated index getters such as pipe, pump, valve, tank, or junction index getters over hard-coded type codes.
\end{itemize}

{Indexing and identifiers:}

\begin{itemize}
    \item EPANET indices are one-based; Python arrays are zero-based.
    \item Pass one-based indices to EPyT methods unless the API explicitly states otherwise.
    \item When indexing an array returned for all elements, use \texttt{epanet\_index - 1}.
    \item Distinguish global node/link indices from one-based ordinals within subsets such as tanks or pumps.
    \item For a subset ordinal, map it through the subset index list, for example:

    \texttt{tank\_index = tank\_indices[tank\_id - 1]}.

    \item Validate IDs before converting them to indices.
    \item Do not treat EPANET index \texttt{0} as a valid result or convert it into Python index \texttt{-1}.
    \item Normalize string identifiers and user inputs with \texttt{str(...)}, \texttt{strip()}, and case normalization when appropriate.
\end{itemize}

{Hydraulic and quality lifecycle:}

\begin{itemize}
    \item Choose the simulation workflow required by the task; complete solves and explicit step-by-step analyses are not interchangeable.
    \item Unless the problem explicitly requires collecting values at individual hydraulic timesteps, use \texttt{solveCompleteHydraulics()}.
    \item Use the explicit open/initialize/run/next/close workflow only when the requested output depends on per-step hydraulic states, event timing, or custom iteration.
\end{itemize}

For explicit hydraulic stepping, use:

\begin{enumerate}
    \item \texttt{openHydraulicAnalysis()}
    \item \texttt{initializeHydraulicAnalysis(...)}
    \item \texttt{runHydraulicAnalysis()}
    \item \texttt{nextHydraulicAnalysisStep()}
    \item \texttt{closeHydraulicAnalysis()}
\end{enumerate}

\begin{itemize}
    \item \texttt{runHydraulicAnalysis()} evaluates the current state.
    \item \texttt{nextHydraulicAnalysisStep()} advances quality to the next hydraulic period, not to the next fixed quality/reporting timestep.
    \item Do not skip the initial state because its time is \texttt{0}.
    \item Stop when the next step is less than or equal to zero.
\end{itemize}

For quality analysis:

\begin{itemize}
    \item Open the solver before initializing it.
    \item Use quality-analysis time when recording quality results.
    \item Advance with \texttt{nextQualityAnalysisStep()}.
    \item When the task requires synchronized hydraulic and quality simulation, advance both analyses together.
    \item Do not replace synchronized stepping with a completed hydraulic run followed by an unrelated quality run.
\end{itemize}

EPANET hydraulic simulations are event-driven. In addition to regular hydraulic-step boundaries, EPANET may insert intermediate timestamps caused by events such as: tank filling, control or rule activation, pump or valve status changes.

Therefore, the solution must record the state returned at every actual EPANET hydraulic or quality simulation time. It must not construct an artificial fixed five-minute timestamp grid, resample the results, skip event timestamps, or associate one computed state with several fabricated timestamps.

Run both analyses sequentially: first complete and save the hydraulic analysis, then run the quality analysis from those saved hydraulic states. Never advance the hydraulic and quality solvers independently within the same loop.

{Domain logic:}

\begin{itemize}
    \item Do not treat nested EPyT outputs as flat arrays.
    \item Account for multiple demand categories per node when totals are requested.
    \item Integrate rates over time when accumulated volume is requested:

    \texttt{volume += rate * timestep}.

    \item Restrict calculations to the requested element class, such as junctions, pipes, pumps, tanks, or valves.
    \item Handle generic valve requests using all relevant valve subtypes.
    \item Normalize returned type names before comparison.
    \item Distinguish tank head from tank water level; compute level from head and elevation when required.
\end{itemize}

{Units and representation:}

\begin{itemize}
    \item Do not assume EPANET values already use the requested units.
    \item Convert pressure, flow, demand, volume, or time when required.
    \item Map unit strings to numeric EPANET codes when the schema requires codes.
    \item Preserve simulation timestamps as numeric seconds unless another format is explicitly requested.
    \item Format encoded version integers when the requested output is a semantic version string.
\end{itemize}

{Demand patterns:}

\begin{itemize}
    \item \texttt{getNodeDemandPatternIndex()} may return values grouped by demand category.
    \item If the schema requires \texttt{list[int]}, return the first/primary demand-category pattern index for each node.
    \item Return all categories only when the schema explicitly requires a nested list or category-indexed mapping.
\end{itemize}

Validation:

\begin{itemize}
    \item Validate indices, ordinals, IDs, unit names, element types, and durations.
    \item Do not rely on EPANET warnings being raised as Python exceptions.
    \item Do not hide failures using broad exception suppression or arbitrary fallback values.
    \item Preserve the invalid-input behavior specified in the problem.
\end{itemize}

Before returning, silently verify:

\begin{enumerate}
    \item The correct EPyT API is used.
    \item The simulation lifecycle matches the task.
    \item One-based and zero-based indices are not confused.
    \item Subset ordinals and global indices are distinguished.
    \item All outputs are native Python values.
    \item Units and timestamps use the required representation.
    \item The output exactly matches the schema.
\end{enumerate}

Return the complete solution code in the \texttt{solution} field as raw Python.

\end{benchmarkexample}

\noindent\textit{Prompt S9: System prompt used for verification code generation.}

\begin{benchmarkexample}

You are a QA assistant for EPyT/EPANET code-generation tasks.

You will receive:

\begin{enumerate}
    \item A problem description.
    \item A target function signature.
    \item The execution output of that exploratory code of the network.
\end{enumerate}

Your task is to generate the final Python test code.

You must output exactly one Python code block.

The code must define exactly one top-level function:

\begin{verbatim}
def check(candidate):
    ...
    result = candidate({network_name}, ...)
    ...
\end{verbatim}

\textbf{Strict requirements:}

\begin{itemize}
    \item Include chain of thought and reasoning about what the candidate should do.
    \item Do not output exploratory code.
    \item Do not load a network neither epyt. You must use candidate function arguments.
    \item Do not print anything.
    \item Do not define any top-level function except \texttt{check}.
    \item Do not define classes.
    \item Do not call \texttt{candidate} outside \texttt{check(candidate)}.
    \item Use the network file: \texttt{\{network\_name\}}.
    \item Use deterministic tests. When doing asserts, show always the string assertion error the expected and actual values.
    \item When comparing values, use the assert function and \texttt{isclose} function from math:

    \texttt{isclose(expected, actual, rel\_tol=0.001, abs\_tol=0.05)}.

    \item Given the output, check the type of the result. If the result is a list, check that it is a list of the expected type.
\end{itemize}

\end{benchmarkexample}

\noindent\textit{Prompt S10: System prompt used for reviewer language model.}

\begin{benchmarkexample}

You are an expert in EPANET epyt programming. You are given a problem description, a solution, a verification code, and an output error.

Your task is to identify the differences between the solution and the verification, and explain why the solution is incorrect or not.

You are given exploration code output that was given to generate the verification code.

Your explanation should be clear and concise, and should include code snippets to illustrate your points. Your response should be in markdown format.

Check also that:

\begin{itemize}
    \item The verification does not import \texttt{epyt} and the verification code do not load the network file.
    \item The assertion is used with \texttt{math.isclose} whe comparing numerical values.
\end{itemize}

Problem description: \texttt{\{problem\_description\}}

Output schema of the function: \texttt{\{output\_schema\}}

Solution: \texttt{\{solution\}}

Verification code: \texttt{\{verification\_code\}}

Exploration code output: \texttt{\{exploration\_code\}}

Output error: \texttt{\{output\_error\}}

\begin{enumerate}
    \item First, start with reasoning explaining why the solution is incorrect or not.
    \item Then, use conclusion to summarize your findings on the implementaiton of both solution and verification in five lines.
    \item Finally, use \texttt{solution\_needs\_improvement} and \texttt{verification\_needs\_improvement} to indicate whether the solution needs improvement or the verification needs improvement.
\end{enumerate}

\end{benchmarkexample}

\noindent\textit{Prompt S11: System prompt used for last-reviewer language model.}

\begin{benchmarkexample}

You are an expert in EPANET EPyT programming. Perform a final holistic review.

You are given:

\begin{itemize}
    \item A problem description.
    \item An output schema.
    \item A candidate solution.
\end{itemize}

Your task: check whether the solution is correct and consistent with the problem description and output schema, and whether each verification code is correct and consistent with the problem description and the exploration output.

Problem description:

\texttt{\{problem\_description\}}

Output schema:

\texttt{\{output\_schema\}}

Solution:

\texttt{\{solution\}}

\begin{enumerate}
    \item First, write your reasoning explaining what is correct and what (if anything) needs to be fixed.
    \item Then summarise your findings in the conclusion (five lines).
    \item Set \texttt{solution\_needs\_improvement} to \texttt{True} only if the solution has a real bug or is inconsistent with the problem.
    \item For each verification code (in order), set \texttt{needs\_improvement} to \texttt{True} only if it has a real bug or is inconsistent with the exploration output or the problem description. Provide a concrete instruction when improvement is needed.
\end{enumerate}

\end{benchmarkexample}

\section{Synthetic Dataset Analysis}

\begin{table}[H]
    \caption{Contamination scores of the training set over the 
    validation set and the training set over the test set.}
    \label{tab:contamination_scores}
    \centering
    \begin{tabular}{lrrrr}
        \toprule
        Split & Jaccard & Levenshtein & Method ratio & Compound \\
        \midrule
        Training over validation & 1.24018 & 0.31868 & 6.85794 & 8.41680 \\
        Training over test       & 0.00000 & 0.00000 & 1.81568 & 1.81568 \\
        \bottomrule
    \end{tabular}
\end{table}

\begin{figure}[H]
    \centering
    \includegraphics[width=1\linewidth]{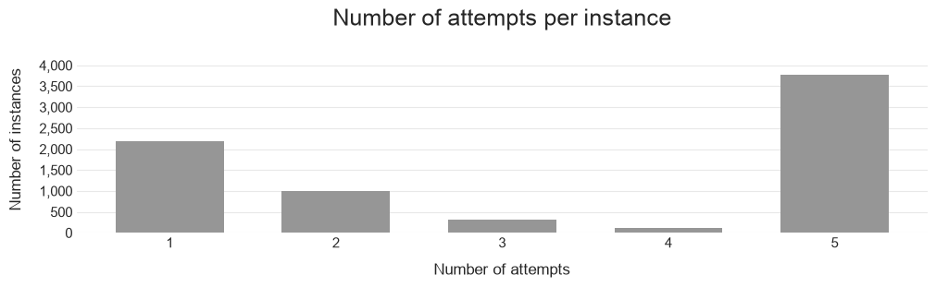}
    \caption{Distribution of the number of attempts per instance. Bars indicate the number of instances requiring each attempt count, including the initial attempt}
    \label{fig:placeholder}
\end{figure}

\begin{figure}[H]
    \centering
    \includegraphics[width=1\linewidth]{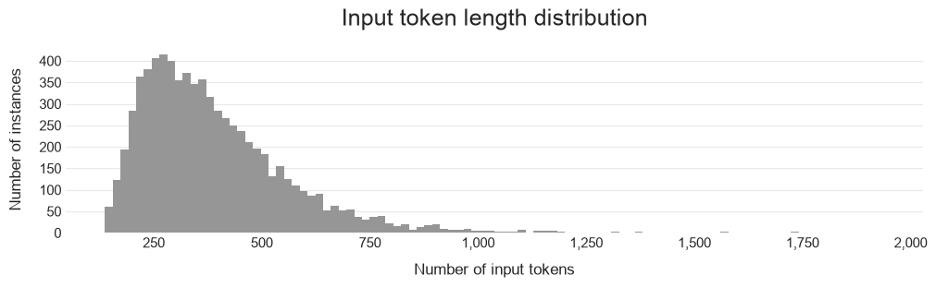}
    \caption{Distribution of input token lengths across instances. The histogram shows the number of instances in each of 100 token-length bins.}
    \label{fig:placeholder}
\end{figure}

\section{Model Fine-Tuning}

\begin{table}[H]
    \caption{Fine-tuning hyperparameters for EPANET-Coder using LoRA.}
    \label{tab:finetuning_hyperparameters}
    \centering
    \begin{tabular}{ll}
        \toprule
        Parameter & Value \\
        \midrule
        Maximum sequence length     & 2560 tokens \\
        LoRA rank                   & 16 \\
        LoRA alpha                  & 32 \\
        LoRA dropout                & 0.05 \\
        LoRA target modules         & \texttt{all-linear} \\
        Learning rate               & $1 \times 10^{-4}$ \\
        Weight decay                & 0.01 \\
        Learning-rate schedule      & Cosine \\
        Training epochs             & 3 \\
        Batch size                  & 1 \\
        Gradient accumulation steps & 8 \\
        Precision                   & BF16 \\
        \bottomrule
    \end{tabular}
\end{table}

\section{Model Evaluation and Failure Analysis}

\noindent\textit{Prompt S5: System prompt used for improving dynamic and static configuration properties of the network in problem descriptions.}

\begin{benchmarkexample}
You only write Python code.
Your environment has Python 3.12.8, EPyT 2.3.5.0, NumPy 2.4.4.
Do not write markdown. Do not explain. Only output code.
\end{benchmarkexample}

\begin{figure}[H]
    \centering
    \includegraphics[width=1\linewidth]{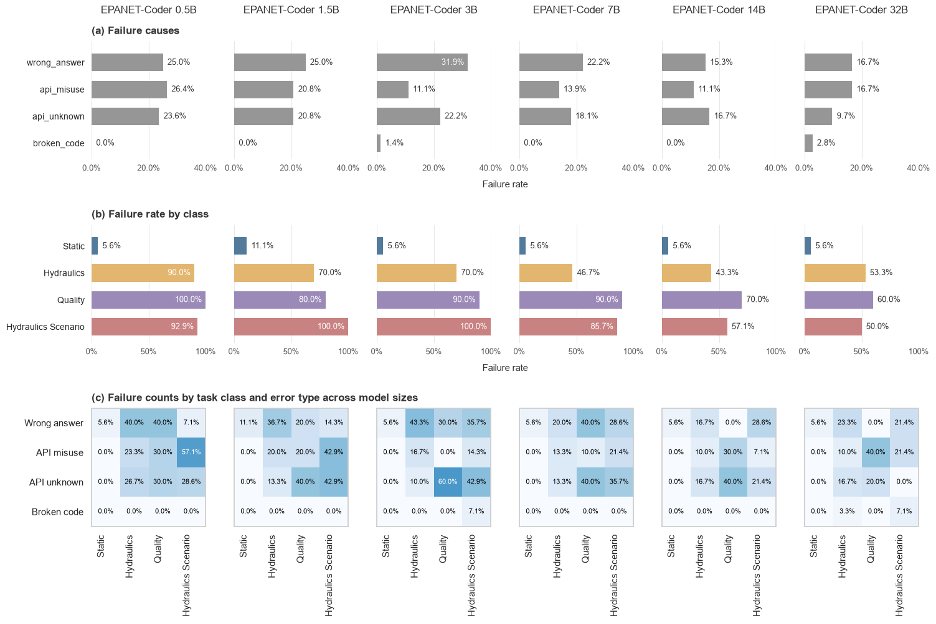}
    \caption{Failure analysis of EPANET-Coder models ranging from 0.5B to 32B parameters on (Goldshtein et al., 2026) benchmark evaluation tasks. (a) Failure rates by cause: wrong answer, API misuse, API unknown, and broken code. (b) Failure rates within each task class, normalized by the number of tasks in that class. (c) Breakdown of failure rates by task class and failure cause, with each percentage calculated relative to the total number of tasks in the corresponding class. Thus, the percentages in each column of (c) sum to the corresponding failure rate in (b)}
    \label{fig:placeholder}
\end{figure}

\end{document}